\documentclass[12pt,letterpaper]{article}
\usepackage[T1]{fontenc}
\usepackage[margin=1in]{geometry}
\usepackage[doublespacing]{setspace}
\usepackage{amsmath,amssymb,amsthm,booktabs,dsfont}
\usepackage[authoryear,round]{natbib}
\usepackage{xr}
\usepackage[hidelinks]{hyperref}
\usepackage{subfiles}

\newtheorem{theorem}{Theorem}
\newtheorem{proposition}{Proposition}
\theoremstyle{definition}
\newtheorem{assumption}{Assumption}
\newtheorem{example}{Example}
\theoremstyle{remark}
\newtheorem{remark}{Remark}
\DeclareMathOperator{\pr}{pr}
\newcommand{\E}{\mathbb E}

\def\T{{ \mathrm{\scriptscriptstyle T} }}

\title{Transporting Treatment Effects with Unobserved Effect Modifiers Using Aggregate Trial Data}
\author{Ying Zhou\\
  \small Department of Statistics, University of Connecticut\\
  \small yzhou@uconn.edu}
\date{}
\begin{document}
\maketitle

\begin{abstract}
\onehalfspacing
We study how to transport treatment effects from multiple randomized trials to a target population when important effect modifiers are unobserved and only aggregate data are available. In such settings, observed baseline covariates may serve as imperfect proxies for the unobserved effect modifiers. We show that even when conditioning on these proxies fails to ensure transportability, their population means, together with trial-specific average treatment effects, may suffice for identification. We establish two complementary identification strategies, one exploiting a mixture relationship among the distributions of unobserved effect modifiers and the other exploiting an affine relationship between conditional average treatment effects and conditional proxy means. Under suitable rank conditions, both yield the same identification formula. A natural weighting estimator based on this formula coincides with the prediction from an unweighted linear meta-regression. Unlike conventional regression variance formulas, our asymptotic variance accounts for the joint sampling variability of the estimated treatment effects and proxy means. We therefore recommend that trial investigators report the joint covariance matrix of these estimates to facilitate accurate interval estimation of transported treatment effects. We illustrate the approach using randomized trials of secukinumab for plaque psoriasis.
\end{abstract}


\section{Introduction}

Randomized trials are routinely conducted to evaluate treatment effects in specific populations. However, their findings may not be directly applicable to other populations when the distributions of treatment effect modifiers differ. For example, if a treatment is more effective among patients with more severe disease, trials enrolling patients with different distributions of disease severity may yield different average treatment effects.
In practice, investigators are often interested in using results from existing randomized trials to estimate the effect of a treatment in a target population that has not been directly studied. This problem, commonly referred to as transporting treatment effects, has received considerable attention in the causal inference literature \citep[see][for a review]{degtiar2023review}.
A central challenge is to account for differences in the distributions of treatment effect modifiers across populations. Common approaches adjust for differences in observed baseline covariates through standardization, weighting or doubly robust estimation \citep{westreich2017transportability,dahabreh2023efficient}.
These approaches typically assume that the conditional average treatment effect given the observed covariates is invariant across populations, an assumption we refer to as conditional transportability \citep{dahabreh2020toward}.

Conditional transportability may fail when important effect modifiers are unobserved or imperfectly measured \citep{nguyen2018sensitivity}.
In the preceding example, suppose that underlying disease severity is imperfectly captured by a clinical assessment score. Even among patients with the same score, the distribution of underlying disease severity may differ across populations, leading to differences in average treatment effects. Thus, the assessment score may be informative about disease severity yet insufficient to ensure conditional transportability.

A further challenge is that individual participant data from randomized trials are often difficult to obtain \citep{nevitt2017exploring}.
Investigators may have access only to published trial summaries, such as estimates of average treatment effects and the means or proportions of selected baseline characteristics. Even when all relevant effect modifiers have been measured in the original trials, these marginal summaries are generally insufficient to implement conventional transportability methods based on outcome regression or individual-level weighting.

Recent work has extended transportability methods to settings where only aggregate data are available from the source trials. \citet{shi2025weighting} combine study-specific treatment effects using weights chosen to balance observed covariate summaries between the source studies and the target population.
\citet{shi2026causally} use reported overall and subgroup-specific treatment effects, together with covariate summaries, to model how treatment effects vary with observed covariates.
Both approaches, however, rely on assumptions that imply conditional transportability given the observed covariates.

Although observed baseline covariates may be insufficient to ensure conditional transportability, they can still serve as informative proxies for unobserved effect modifiers. Drawing on proximal causal inference methods developed to address unmeasured confounding \citep{cui2024semiparametric},
\citet{su2026proximal} exploit individual-level proxy measurements to account for unobserved effect modifiers in indirect comparisons between two randomized trials evaluating different treatments against a common comparator. We consider a different setting in which multiple randomized trials evaluate the same treatment against a common comparator and only aggregate data are available from both the source and target populations. Can the target average treatment effect be identified from trial-specific average treatment effects and population-level proxy means, even when conditional transportability given the observed proxies fails?

The availability of multiple randomized trials provides an opportunity to address this question. Differences in the distributions of unobserved effect modifiers across populations may induce variation in both average treatment effects and observed proxy means. This common source of variation suggests that weights that balance the proxy means between the source trials and the target population may also recover the target average treatment effect.

We establish two complementary identification strategies. The first exploits a mixture relationship among the distributions of unobserved effect modifiers without restricting how these modifiers affect the treatment effect. The second assumes an affine relationship between conditional average treatment effects and conditional proxy means without restricting how the distributions of the modifiers vary across populations. Under suitable rank conditions, both strategies yield the same identification formula, without requiring investigators to determine which holds.

We further show that the proposed weighting estimator is numerically equivalent to the prediction from an unweighted linear meta-regression, providing a causal justification for such predictions in the presence of unobserved effect modifiers. 
For inference, we establish the asymptotic normality of the estimator and derive a variance formula that accounts for the joint sampling variability of these estimates. When only marginal standard errors are available, we investigate the performance of a variance approximation that ignores their dependence. Our variance formula suggests that trial investigators should report the joint covariance matrix of treatment effect and baseline summary estimates to enable more accurate inference in subsequent evidence synthesis. We illustrate the proposed approach through simulations and an application to randomized trials of secukinumab for plaque psoriasis.

\section{Setting and identification}
\label{sec:identification}

We consider $J$ randomized trials evaluating the same treatment against a common comparator in different populations. Our goal is to estimate the average treatment effect in a target population for which only baseline information is available.
Let $e=1,\ldots,J$ index the source trial populations and let $T$ denote the target population. We write $\E_s$ for expectation with respect to population $s$, where $s\in\{1,\ldots,J,T\}$. Let $A\in\{0,1\}$ denote treatment assignment, and $Y(a)$ the potential outcome under assignment $a$. For each source population $e$, define the average treatment effect $t_e=\E_e\{Y(1)-Y(0)\}$. 
We assume that each source trial is internally valid, so that $t_e$ is identified within trial $e$. Our estimand is the target average treatment effect
$
    \psi=\E_T\{Y(1)-Y(0)\}.
$

The target average treatment effect $\psi$ may differ from the source trial effects $t_1,\ldots,t_J$ because the populations may differ in the distribution of factors that modify treatment effects. Let $U$ denote a vector of potentially unobserved effect modifiers and $G_s$ its distribution in population $s$. Even though $U$ is not fully observed, information about $U$ may be available through a vector of observed baseline measurements $W\in\mathbb{R}^K$.

Let $m_s=\E_s(W)$ denote the vector of baseline means in population \(s\). We consider a setting in which only aggregate data are available from both the source trials and the target population. Specifically, each source trial provides estimates of its average treatment effect $\widehat t_e$ and baseline means $\widehat m_e$, whereas only estimates of baseline means $\widehat m_T$ are available from the target population. 
At the population level, our question is whether $\psi$ can be identified from $\{(t_e,m_e):e=1,\ldots,J\}$ and $m_T$ alone. To address this question, we first impose a common structure on treatment effect modification across populations.

\begin{assumption}[Common conditional average treatment effect]
\label{ass:common-effect}
There exists a function $\tau$ such that
$
    \E_s\{Y(1)-Y(0)\mid U=u\}=\tau(u)
$
for all $s\in\{1,\ldots,J,T\}$ and $G_s$-almost every $u$.
\end{assumption}

Assumption~\ref{ass:common-effect} requires that individuals with the same value of $U$ have the same conditional average treatment effect across populations, although the function $\tau(\cdot)$ need not be known. The conditional expectations of $Y(1)$ and $Y(0)$ given $U$ may differ across populations, provided that their difference remains the same.
By the law of iterated expectations, $t_e=\int\tau(u)\,dG_e(u)$ and $\psi=\int\tau(u)\,dG_T(u).$

When $U$ is unobserved, we cannot directly adjust for differences in its distribution across populations. However, the observed baseline measurements $W$ may serve as proxies for $U$. 
To relate the observed baseline means to the distribution of $U$, we impose the following assumption.

\begin{assumption}[Common conditional proxy means]
\label{ass:common-proxy}
There exists a vector-valued function $q$ such that
$
    \E_s(W\mid U=u)=q(u)
$
for all $s\in\{1,\ldots,J,T\}$ and $G_s$-almost every $u$.
\end{assumption}

Assumption~\ref{ass:common-proxy} imposes a common, possibly unknown conditional mean function $q(\cdot)$ across populations but places no further restrictions on the conditional distribution of $W$ given $U$.
This assumption may be plausible when $W$ is measured using standardized procedures across populations. For example, a common clinical assessment protocol may yield similar average scores among patients with the
same underlying disease severity. By the law of iterated expectations,
$
    m_s=\int q(u)\,dG_s(u)
$
for all $s\in\{1,\ldots,J,T\}$. 

Importantly, Assumptions~\ref{ass:common-effect} and~\ref{ass:common-proxy} do not require the conditional average treatment effect given $W$ to be the same across populations, nor do they require conditional independence between $W$ and $Y(a)$ given $U$.
This is further illustrated in Example \ref{example} at the end of this section.

Under Assumptions~\ref{ass:common-effect} and~\ref{ass:common-proxy}, differences in both average treatment effects and baseline means across populations arise through differences in the distribution of $U$.
This common source of variation suggests that balancing the observed baseline means across populations may help account for heterogeneity in average treatment effects. 
Specifically, consider a set of weights $\lambda_1,\ldots,\lambda_J$ satisfying the balancing equations
\begin{equation}
    \sum_{e=1}^J\lambda_e=1,\qquad
    \sum_{e=1}^J\lambda_e m_e=m_T.
    \label{eq:balance}
\end{equation}
We defer discussion of the existence and uniqueness of such weights until later. 
Our question is under what conditions the same weights recover the target average treatment effect, that is,
\begin{equation}
    \sum_{e=1}^J\lambda_e t_e=\psi.
    \label{eq:transport}
\end{equation}
\begin{proposition}[Identification bias]
\label{prop:bias}
Suppose that Assumptions~\ref{ass:common-effect}
and~\ref{ass:common-proxy} hold. For any weights
$\lambda_1,\ldots,\lambda_J$ satisfying \eqref{eq:balance}
and any $\alpha\in\mathbb{R}$ and $\beta\in\mathbb{R}^K$,
\begin{equation}
    \sum_{e=1}^J\lambda_e t_e-\psi
    =
    \int\{\tau(u)-\alpha-\beta^{\T} q(u)\}
    \,d\left(\sum_{e=1}^J\lambda_eG_e-G_T\right)(u).
    \label{eq:bias-identity}
\end{equation}
\end{proposition}

Proposition~\ref{prop:bias} shows that the identification bias depends jointly on how closely the weighted source distributions of $U$ reproduce its target distribution and how well an affine function of $q$ approximates $\tau$.
In particular, the bias vanishes if either the signed measure or the integrand in \eqref{eq:bias-identity} vanishes. This observation motivates two complementary identification strategies.
The first one concerns the relationship between the distributions of $U$ in the source and target populations.

\begingroup
\renewcommand{\theassumption}{\arabic{assumption}P}
\begin{assumption}[Population mixture]
\label{ass:mixture}
There exist nonnegative weights $w_1,\ldots,w_J$ satisfying
$\sum_{e=1}^Jw_e=1$ such that
$
    G_T=\sum_{e=1}^Jw_eG_e.
$
\end{assumption}
\endgroup

Under Assumption~\ref{ass:mixture}, the distribution of $U$ in the target population can be represented as a mixture of its distributions in the source trials. Consequently, the mixture weights balance the expectation of every integrable function of $U$, including both $q(U)$ and $\tau(U)$. Under Assumptions~\ref{ass:common-effect} and~\ref{ass:common-proxy}, the mixture weights $w_1,\ldots,w_J$ therefore satisfy both \eqref{eq:balance} and \eqref{eq:transport}.
If the balancing equations \eqref{eq:balance} have a unique solution, the mixture weights can be recovered from the observed baseline means alone. When multiple solutions exist, however, different balancing weights may yield different weighted treatment effects.
Identification is nevertheless guaranteed if all balancing solutions yield the same weighted treatment effect.

The second identification strategy concerns the relationship between the conditional average treatment effect and the conditional proxy means.

\addtocounter{assumption}{-1}
\begingroup
\renewcommand{\theassumption}{\arabic{assumption}B}
\ifdefined\theHassumption
    \renewcommand{\theHassumption}{\arabic{assumption}B}
\fi
\begin{assumption}[Effect bridge]
\label{ass:bridge}
There exist $\alpha_0\in\mathbb{R}$ and $\beta_0\in\mathbb{R}^{K}$ such that
$
    \tau(u)=\alpha_0+\beta_0^{\T} q(u)
$
for all $s\in\{1,\ldots,J,T\}$ and $G_s$-almost every $u$.
\end{assumption}
\endgroup

Assumption~\ref{ass:bridge} requires that the conditional average treatment effect be an affine function of the conditional proxy means. Taking expectations with respect to $G_s$ gives
$t_e=\alpha_0+\beta_0^{\T} m_e$ and $\psi=\alpha_0+\beta_0^{\T} m_T$.
Consequently, any weights satisfying \eqref{eq:balance} also satisfy \eqref{eq:transport}, even when the weighted source distribution of $U$ differs from its target distribution.

The two assumptions have different implications for covariate balancing. Under Assumption~\ref{ass:mixture}, there exists a set of balancing weights satisfying \eqref{eq:balance} that recovers the target average treatment effect, whereas under Assumption~\ref{ass:bridge}, any set of balancing weights satisfying \eqref{eq:balance} recovers the target average treatment effect, provided such weights exist. It therefore remains to determine whether the balancing equations \eqref{eq:balance} admit a solution and whether all solutions yield the same weighted treatment effect. To this end, define
$b_s=(1,m_s^{\T})^{\T}\in\mathbb{R}^{K+1}$, 
$B=(b_1,\ldots,b_J)\in\mathbb{R}^{(K+1)\times J}$,
$t=(t_1,\ldots,t_J)^{\T}\in\mathbb{R}^J.$
The balancing equations \eqref{eq:balance} can be written as $B\lambda=b_T$ and hence admit a solution if and only if $b_T\in\operatorname{col}(B)$. Since any two solutions differ by an element of the null space of $B$, the weighted treatment effect $\lambda^{\T} t$ is invariant across all solutions if and only if $t$ is orthogonal to this null space, or equivalently, $t\in\operatorname{col}(B^{\T})$.
The first condition holds automatically under Assumption~\ref{ass:mixture}, whereas the second holds automatically under Assumption~\ref{ass:bridge}. These observations lead to our main identification result.

\begin{theorem}[Identification]
\label{thm:identification}
Suppose that Assumptions~\ref{ass:common-effect} and~\ref{ass:common-proxy} hold. If either
(i) Assumption~\ref{ass:mixture} holds and $t\in\operatorname{col}(B^{\T})$, or 
(ii) Assumption~\ref{ass:bridge} holds and $b_T\in\operatorname{col}(B)$,
then the target average treatment effect is identified as
\begin{equation}\label{eq:identification}
    \psi=\lambda^{\T} t=b_T^{\T}\theta
    =t^{\T} B^\dagger b_T,
\end{equation}
where $\lambda$ and $\theta$ are any solutions to $B\lambda=b_T$ and $B^{\T}\theta=t$, respectively, and $\dagger$ denotes the Moore--Penrose inverse.
\end{theorem}

Theorem~\ref{thm:identification} establishes a common identification formula under two complementary sets of conditions, without requiring investigators to specify which holds.

\begin{remark}
\label{rem:rank}
Suppose that Assumptions~\ref{ass:common-effect} and~\ref{ass:common-proxy} hold and that $B$ has full rank, i.e., $\operatorname{rank}(B)=\min(K+1,J)$. When $K+1\geq J$, $B$ has full column rank, so that $t\in\operatorname{col}(B^{\T})$ holds automatically and Assumption~\ref{ass:mixture} suffices for identification. When $K+1\leq J$, $B$ has full row rank, so that $b_T\in\operatorname{col}(B)$ holds automatically and Assumption~\ref{ass:bridge} suffices for identification. In particular, when $K+1=J$, $B$ is nonsingular, both column-space conditions hold automatically, and either assumption suffices for identification. In this case, \eqref{eq:identification} reduces to $\psi=t^{\T} B^{-1}b_T$.
\end{remark}

The following example illustrates how aggregate proxy means can facilitate identification even when conditional transportability given the observed proxies fails.

\begin{example}\label{example}
Suppose that $U\sim\mathcal{N}(\mu_e,1)$ in source trial $e=1,2$, with $\mu_1=0$ and $\mu_2=2$. In all populations, let $W=U+\varepsilon$ and $Y(a)=U+aU^2+\eta$, where $(\varepsilon,\eta)$ is independent of $U$ and jointly normal with zero means, unit variances and correlation $\rho\in(0,1)$. Then $\operatorname{cov}\{W,Y(a)\mid U\}=\rho$ for $a=0,1$, so that $W$ and $Y(a)$ remain associated conditional on $U$. Nevertheless, $q(u)=u$ and $\tau(u)=u^2$, so that Assumptions~\ref{ass:common-effect} and~\ref{ass:common-proxy} hold, whereas Assumption~\ref{ass:bridge} fails.

Although $W$ is informative about $U$, the conditional distribution of $U$ given $W$ differs across trials. In particular,
$
    \E_e\{Y(1)-Y(0)\mid W=w\}
    =1/2+(w+\mu_e)^2/4,
$
so that conditional transportability given $W$ fails.

Now suppose that $G_T=\pi G_1+(1-\pi)G_2$ for some unknown $\pi\in[0,1]$, so that Assumption~\ref{ass:mixture} holds. Since $m_s=\E_s(W)=\E_s(U)$ for all populations, this mixture relationship implies that $m_T=\pi m_1+(1-\pi)m_2$. As $m_1=0$ and $m_2=2$, the mixture weight is uniquely identified as $\pi=(2-m_T)/2$. For instance, if $m_T=1$, then $\pi=1/2$. Since $t_1=1$ and $t_2=5$, the target average treatment effect is identified as $\psi=(t_1+t_2)/2=3$.
\end{example}

\section{Estimation and inference}
\label{sec:estimation}

The identification formula $\psi = \lambda^\T t$ suggests estimating $\psi$ by a weighted average of the estimated treatment effects across the source trials.
Since sampling variability may prevent exact balance of the estimated baseline means, we choose weights that minimize the squared Euclidean distance between the weighted source baseline means and the target baseline means, subject to the constraint that the weights sum to one. When multiple minimizers exist, we select the one with the smallest Euclidean norm.
Specifically, we propose the estimator
\begin{equation}
    \widehat\psi=\sum_{e=1}^J\widehat\lambda_e\widehat t_e,
    \qquad
    \widehat\lambda=\frac{1}{J}1_J+
    \widehat M_c^\dagger\left(\widehat m_T-\frac{1}{J}\sum_{e=1}^J\widehat m_e\right),
    \label{eq:estimator}
\end{equation}
where $1_J$ is the vector of $J$ ones,
and
$\widehat M_c=(\widehat m_1-J^{-1}\sum_{e=1}^J\widehat m_e,\ldots,
\widehat m_J-J^{-1}\sum_{e=1}^J\widehat m_e)$.

The estimator in \eqref{eq:estimator} can equivalently be expressed as a prediction from a linear meta-regression. Let $(\widehat\alpha,\widehat\beta)$ denote the coefficients obtained by regressing the estimated treatment effects on the estimated baseline means across the source trials,
    \((\widehat\alpha,\widehat\beta)
    \in\arg\min_{\alpha,\beta}
    \sum_{e=1}^J
    (\widehat t_e-\alpha-\beta^{\T}\widehat m_e)^2.
    \)
When the solution is nonunique, we select the smallest Euclidean norm slope vector. Then $\widehat\psi=\widehat\alpha+ \widehat\beta^{\T}\widehat m_T$. 
See the Supplementary Material for the derivation of \eqref{eq:estimator} and this equivalence.

Intuitively, this meta-regression prediction assumes that the linear relationship between baseline means and average treatment effects across the source trials extends to the target population. Under Assumption~\ref{ass:bridge}, such a relationship follows directly by taking expectations of the effect bridge. Interestingly, an effect bridge is not necessary. Under condition (i) of Theorem~\ref{thm:identification}, the same mixture weights reproduce both the target baseline means and the target average treatment effect, thereby preserving the linear relationship.

For the remainder of this section, let $\lambda=B^\dagger b_T$ denote the minimum-norm population balancing weights and let $\beta = (M_c^\dagger)^{\T} t$ denote the population counterpart of $\widehat\beta$.
Let $n_s$ denote the sample size in population $s$ and $N=\sum_{s\in\{1,\ldots,J,T\}}n_s$. We impose the following regularity conditions.

\begin{assumption}[Sampling and asymptotic normality]
\label{ass:sampling}
(i) The samples from the source trials and the target population are mutually independent.
(ii) The numbers of source trials $J$ and baseline measurements $K$ are fixed. For each $s\in\{1,\ldots,J,T\}$, $n_s\to\infty$ and $n_s/N\to\rho_s\in(0,1)$ as $N\to\infty$.
(iii) For each source trial $e=1,\ldots,J$,
$\displaystyle
        \sqrt{n_e}
        \begin{pmatrix}
            \widehat t_e-t_e\\
            \widehat m_e-m_e
        \end{pmatrix}
        \overset{d}{\longrightarrow}
        \mathcal{N}(0,\Sigma_e),
$
and, for the target population,
$
        \sqrt{n_T}(\widehat m_T-m_T)
        \overset{d}{\to}
        \mathcal{N}(0,\Sigma_T),
$
where $\Sigma_e$ and $\Sigma_T$ are finite covariance matrices.
\end{assumption}
Assumption 4(iii) allows both unadjusted and covariate-adjusted estimators of trial-specific treatment effects, such as the difference-in-means and analysis of covariance estimators, respectively.

\begin{theorem}[Asymptotic normality]
\label{th:linear}
Under the conditions of Theorem~\ref{thm:identification} and Assumption~\ref{ass:sampling}, if $\operatorname{rank}(B)=\min(K+1,J)$, then $\widehat\psi$ is consistent for $\psi$ and admits the asymptotic expansion
\begin{equation}
\begin{aligned}
    \widehat\psi-\psi
    =\sum_{e=1}^J\lambda_e
    \left\{(\widehat t_e-t_e)
    -\beta^{\T}(\widehat m_e-m_e)\right\}
    +\beta^{\T}(\widehat m_T-m_T)
    +o_p(N^{-1/2}).
\end{aligned}
\label{eq:linear}
\end{equation}
With $c_\beta=(1,-\beta^{\T})^{\T}$, we have
$
    \sqrt{N}(\widehat\psi-\psi)
    \overset{d}{\longrightarrow}\mathcal{N}(0,V),
$
where
\begin{equation}
    V=\sum_{e=1}^J
    \frac{\lambda_e^2}{\rho_e}
    c_\beta^{\T}\Sigma_e c_\beta
    +\frac{1}{\rho_T}\beta^{\T}\Sigma_T\beta. 
    \label{eq:asymptotic-variance}
\end{equation}

\end{theorem}

When $K+1<J$, the proposed estimator coincides with the ordinary least-squares (OLS) prediction at the estimated target baseline means. However, conventional OLS standard errors generally do not provide valid inference for $\psi$, as they treat the estimated baseline means as fixed. When $K+1\geq J$ and the estimated design matrix has rank $J$, the fitted meta-regression interpolates all trial-specific treatment effect estimates, leaving no residual degrees of freedom for variance estimation. In either case, Theorem~\ref{th:linear} provides an asymptotic variance formula that accounts for sampling variability in both the estimated treatment effects and baseline means, as well as their within-trial dependence.

When consistent estimates of $\Sigma_e$ and $\Sigma_T$ are available, a consistent estimator $\widehat V$ is obtained by substituting $\widehat\lambda$, $\widehat\beta$, $\widehat\rho_s=n_s/N$ and the estimated covariance matrices into \eqref{eq:asymptotic-variance}. Provided that $V>0$, an asymptotic $100(1-\delta)\%$ confidence interval for $\psi$ is given by
$
    \widehat\psi\pm
    z_{1-\delta/2}\sqrt{\widehat V/N},
$
where $z_p$ denotes the $p$th quantile of the standard normal distribution.

Published trial reports often provide marginal standard errors but omit covariances among the estimated summaries. Consequently, the asymptotic variance in \eqref{eq:asymptotic-variance} cannot generally be recovered from the reported information. In such settings, we use a diagonal approximation that sets all unreported covariances to zero.

In simulations reported in Section~\ref{sec:simulation} of the Supplementary Material, the proposed estimator exhibited little bias when either identification condition held alone. Across scenarios in which at least one identification condition held, empirical coverage of nominal $95\%$ confidence intervals ranged from $94.6\%$ to $96.8\%$ using the full covariance matrices and from $92.0\%$ to $98.1\%$ using the diagonal approximation.

\vspace{-2mm}
\section{Transporting the effect of secukinumab in plaque psoriasis}
\label{sec:psoriasis}

We considered four phase III randomized, double-blind trials comparing secukinumab 300~mg with placebo for moderate-to-severe plaque psoriasis, namely ERASURE and FIXTURE \citep{langleyPsoriasis}, FEATURE \citep{blauveltFeature}, and JUNCTURE \citep{paulJuncture}.
The outcome was a reduction of at least $75\%$ from baseline in the Psoriasis Area and Severity Index at week~12 (PASI~75). We estimated the risk difference in the ERASURE population by transporting treatment effects from FIXTURE, FEATURE and JUNCTURE.
We used only baseline summaries from ERASURE for estimation, reserving its randomized treatment effect estimate for validation.

The aggregate data were obtained from the published trial reports and the statistical review conducted by the U.S. Food and Drug Administration \citep{fdaSecukinumab}. Specifically, we extracted response counts from Tables~1 and~2 of the review and baseline summaries from \citet{langleyPsoriasis} and Tables~27 and~28 of the review. Consistent with the original trial analyses, participants with missing week-12 outcomes were classified as nonresponders.

We selected two baseline measurements, body weight and the percentage of body surface area affected by psoriasis (BSA). At a fixed dose, body weight may provide information about drug exposure, while BSA measures the extent of disease. These measurements may therefore capture different aspects of underlying treatment responsiveness. We sought to balance their means across the source trials to reproduce those in the ERASURE population.

\vspace{-1mm}
\begin{table}[htbp]
\centering
\caption{Baseline means (standard errors), week-12 PASI 75 responses and estimated balancing weights for the psoriasis trials. Baseline summaries include all randomized arms. Response counts refer only to secukinumab 300 mg and placebo.}
\label{tab:psoriasis}
\small
\setlength{\tabcolsep}{4pt}
\begin{tabular}{@{}lrrrrrr@{}}
\toprule
Trial & $n$ & Weight (kg) & BSA (\%) & Secukinumab
& Placebo & $\widehat\lambda_e$ \\
\midrule
FIXTURE  & 1306 & 83.30 (0.58) & 34.40 (0.52)
         & 249/327 & 16/326 & 0.374 \\
FEATURE  & 177  & 91.67 (1.86) & 32.00 (1.30)
         & 44/59 & 0/59 & 0.417 \\
JUNCTURE & 182  & 91.67 (1.91) & 27.34 (1.12)
         & 52/60 & 2/61 & 0.209 \\
\midrule
ERASURE  & 738  & 88.54 (0.88) & 31.92 (0.67)
         & 200/245 & 11/248 & --- \\
\bottomrule
\end{tabular}
\end{table}

Since the joint covariance matrices were unavailable, we used the diagonal approximation described in Section~\ref{sec:estimation} to construct confidence intervals. Table~\ref{tab:psoriasis} presents the baseline summaries, response counts and estimated balancing weights. The estimated risk differences in FIXTURE, FEATURE and JUNCTURE were $71.2$, $74.6$ and $83.4$ percentage points, respectively. All three estimated balancing weights were positive, indicating that the target baseline means lay within the convex hull of the source baseline means. 

Applying these weights yielded a transported risk difference of $75.2$ percentage points, in close agreement with the benchmark estimate of $77.2$ percentage points obtained from the randomized comparison of secukinumab 300~mg with placebo in ERASURE. For the transported estimate, the diagonal approximation yielded a standard error of $3.3$ percentage points and a nominal $95\%$ confidence interval of $(68.8, 81.6)$ percentage points. Although the diagonal approximation does not affect the point estimate, it may overestimate or underestimate the standard error, underscoring the value of reporting joint covariance estimates for interval estimation.

\vspace{-2.5mm}
\section*{Supplementary material}\label{SM}

The Supplementary Material includes proofs of Proposition~\ref{prop:bias} and Theorems~\ref{thm:identification} and \ref{th:linear},  derivations of balancing weights and equivalence to linear meta-regression, and the simulation study.

\vspace{-2.5mm}
\section*{Statement on AI use}

During the preparation of this work, the author used ChatGPT-6.3 Astra (OpenAI) in order to improve the clarity and readability of the manuscript and to assist with code development. The author takes full responsibility for the content of the publication.

\vspace{-2.5mm}
\bibliographystyle{plainnat-nodoi}
\bibliography{ref}

@misc{fdaSecukinumab,
  author       = {{U.S. Food and Drug Administration}},
  year         = {2014},
  title        = {Statistical review and evaluation: Clinical studies},
  howpublished = {{Cosentyx} (secukinumab), {BLA} 125504/0. 
                  Center for Drug Evaluation and Research},
  note         = {{Reference ID} 3623211}
}

@article{langleyPsoriasis,
  author = {Langley, Richard G. and Elewski, Boni E. and Lebwohl, Mark and others},
  title = {Secukinumab in plaque psoriasis---results of two phase 3 trials},
  journal = {New England Journal of Medicine},
  year = {2014},
  volume = {371},
  pages = {326--338},
  doi = {10.1056/NEJMoa1314258}
}

@article{blauveltFeature,
  author = {Blauvelt, A. and Prinz, J. C. and Gottlieb, A. B.
            and Kingo, K. and Sofen, H. and Ruer-Mulard, M.
            and Singh, V. and Pathan, R. and Papavassilis, C.
            and Cooper, S. and {FEATURE Study Group}},
  title = {Secukinumab administration by pre-filled syringe:
           efficacy, safety and usability results from a
           randomized controlled trial in psoriasis
           ({FEATURE})},
  journal = {British Journal of Dermatology},
  year = {2015},
  volume = {172},
  number = {2},
  pages = {484--493},
  doi = {10.1111/bjd.13348}
}

@article{paulJuncture,
  author = {Paul, C. and Lacour, J.-P. and Tedremets, L.
            and Kreutzer, K. and Jazayeri, S. and Adams, S.
            and Guindon, C. and You, R. and Papavassilis, C.
            and {JUNCTURE Study Group}},
  title = {Efficacy, safety and usability of secukinumab
           administration by autoinjector/pen in psoriasis:
           a randomized, controlled trial ({JUNCTURE})},
  journal = {Journal of the European Academy of Dermatology
             and Venereology},
  year = {2015},
  volume = {29},
  number = {6},
  pages = {1082--1090},
  doi = {10.1111/jdv.12751}
}

@misc{shi2025weighting,
  author  = {Shi, Wenqi and Zubizarreta, Jos{\'e} R.},
  title   = {On the use of weighting for personalized and
             transparent evidence synthesis},
  howpublished = {arXiv preprint arXiv:2509.00228},
  year    = {2025},
  doi     = {10.48550/arXiv.2509.00228}
}

@misc{shi2026causally,
  author  = {Shi, Qingyang and van Amsterdam, Wouter A. C.
             and la Bastide-van Gemert, Sacha and Feenstra, Talitha
             and Dahabreh, Issa J.},
  title   = {Causally-interpretable meta-analysis using aggregate data},
  howpublished = {arXiv preprint arXiv:2605.27272},
  year    = {2026},
  doi     = {10.48550/arXiv.2605.27272}
}

@article{degtiar2023review,
  author  = {Degtiar, Irina and Rose, Sherri},
  title   = {A review of generalizability and transportability},
  journal = {Annual Review of Statistics and Its Application},
  year    = {2023},
  volume  = {10},
  pages   = {501--524},
  doi     = {10.1146/annurev-statistics-042522-103837}
}

@article{westreich2017transportability,
  author  = {Westreich, Daniel and Edwards, Jessie K. and
             Lesko, Catherine R. and Stuart, Elizabeth and
             Cole, Stephen R.},
  title   = {Transportability of trial results using inverse odds
             of sampling weights},
  journal = {American Journal of Epidemiology},
  year    = {2017},
  volume  = {186},
  number  = {8},
  pages   = {1010--1014},
  doi     = {10.1093/aje/kwx164}
}

@article{dahabreh2020toward,
  author  = {Dahabreh, Issa J. and Petito, Lucia C. and
             Robertson, Sarah E. and Hern{\'a}n, Miguel A. and
             Steingrimsson, Jon A.},
  title   = {Toward causally interpretable meta-analysis:
             Transporting inferences from multiple randomized
             trials to a new target population},
  journal = {Epidemiology},
  year    = {2020},
  volume  = {31},
  number  = {3},
  pages   = {334--344},
  doi     = {10.1097/EDE.0000000000001177}
}

@article{dahabreh2023efficient,
  author  = {Dahabreh, Issa J. and Robertson, Sarah E. and
             Petito, Lucia C. and Hern{\'a}n, Miguel A. and
             Steingrimsson, Jon A.},
  title   = {Efficient and robust methods for causally interpretable
             meta-analysis: Transporting inferences from multiple
             randomized trials to a target population},
  journal = {Biometrics},
  year    = {2023},
  volume  = {79},
  number  = {2},
  pages   = {1057--1072},
  doi     = {10.1111/biom.13716}
}

@article{nguyen2018sensitivity,
  author  = {Nguyen, Trang Quynh and Ackerman, Benjamin and
             Schmid, Ian and Cole, Stephen R. and
             Stuart, Elizabeth A.},
  title   = {Sensitivity analyses for effect modifiers not observed
             in the target population when generalizing treatment
             effects from a randomized controlled trial: Assumptions,
             models, effect scales, data scenarios, and implementation
             details},
  journal = {PLOS ONE},
  year    = {2018},
  volume  = {13},
  number  = {12},
  pages   = {e0208795},
  doi     = {10.1371/journal.pone.0208795}
}

@article{nevitt2017exploring,
  author  = {Nevitt, Sarah J. and Marson, Anthony G. and
             Davie, Becky and Reynolds, Sally and
             Williams, Lisa and Tudur Smith, Catrin},
  title   = {Exploring changes over time and characteristics
             associated with data retrieval across individual
             participant data meta-analyses: Systematic review},
  journal = {BMJ},
  year    = {2017},
  volume  = {357},
  pages   = {j1390},
  doi     = {10.1136/bmj.j1390}
}

@article{su2026proximal,
  author  = {Su, Zehao and Rytgaard, Helene C. and
             Ravn, Henrik and Eriksson, Frank},
  title   = {Proximal indirect comparison},
  journal = {Biometrika},
  year    = {2026},
  volume  = {113},
  number  = {1},
  pages   = {asaf044},
  doi     = {10.1093/biomet/asaf044}
}

@article{cui2024semiparametric,
  author = {Cui, Yifan and Pu, Hongming and Shi, Xu
            and Miao, Wang and Tchetgen Tchetgen, Eric},
  title = {Semiparametric Proximal Causal Inference},
  journal = {Journal of the American Statistical Association},
  year = {2024},
  volume = {119},
  number = {546},
  pages = {1348--1359},
  doi = {10.1080/01621459.2023.2191817}
}

\clearpage

\ifSubfilesClassLoaded{\def\mainprefix{M-}}{\def\mainprefix{}}
\ifSubfilesClassLoaded{\title{Supplementary Material for ``Transporting Treatment Effects with Unobserved Effect Modifiers Using Aggregate Trial Data''}\maketitle}{%
  \begin{center}
  {\Large\bfseries Supplementary Material for ``Transporting Treatment Effects with Unobserved Effect Modifiers Using Aggregate Trial Data''\par}
  \medskip
  Ying Zhou
  \end{center}
}
\setcounter{section}{0}
\renewcommand{\thesection}{S\arabic{section}}
\renewcommand{\theHsection}{supp.\arabic{section}}
\setcounter{equation}{0}
\renewcommand{\theequation}{S\arabic{equation}}
\renewcommand{\theHequation}{supp.\arabic{equation}}
\setcounter{table}{0}
\renewcommand{\thetable}{S\arabic{table}}
\renewcommand{\theHtable}{supp.\arabic{table}}
\setcounter{figure}{0}
\renewcommand{\thefigure}{S\arabic{figure}}
\renewcommand{\theHfigure}{supp.\arabic{figure}}

The Supplementary Material is organized as follows.
Section~\ref{sec:supp-proofs} provides proofs of Proposition~\ref{\mainprefix prop:bias}
and Theorems~\ref{\mainprefix thm:identification} and~\ref{\mainprefix th:linear}.
Section~\ref{sec:balancing-weights} derives the proposed balancing weights.
Section~\ref{sec:equivalence} establishes the equivalence between the
weighting estimator and prediction from an unweighted linear meta-regression.
Section~\ref{sec:simulation} describes the simulation design and presents
the results.

\section{Proofs}
\label{sec:supp-proofs}
\subsection{Proof of Proposition~\ref{\mainprefix prop:bias}}
Under Assumptions~\ref{\mainprefix ass:common-effect} and~\ref{\mainprefix ass:common-proxy}, the law of iterated expectations gives
\[
    t_e=\int\tau(u)\,dG_e(u),\qquad
    \psi=\int\tau(u)\,dG_T(u),\qquad
    m_s=\int q(u)\,dG_s(u).
\]
Define the signed measure $\Delta_\lambda=\sum_{e=1}^J\lambda_eG_e-G_T$. By the balancing equations~\eqref{\mainprefix eq:balance},
\[
    \int d\Delta_\lambda(u)
    =\sum_{e=1}^J\lambda_e-1=0,
    \qquad
    \int q(u)\,d\Delta_\lambda(u)
    =\sum_{e=1}^J\lambda_em_e-m_T=0.
\]
Consequently, for any $\alpha\in\mathbb{R}$ and $\beta\in\mathbb{R}^K$,
\begin{align*}
    \sum_{e=1}^J\lambda_et_e-\psi
    &=\int\tau(u)\,d\Delta_\lambda(u)\\
    &=\int\{\tau(u)-\alpha-\beta^{\T} q(u)\}
    \,d\Delta_\lambda(u),
\end{align*}
which establishes~\eqref{\mainprefix eq:bias-identity}.

\subsection{Proof of Theorem~\ref{\mainprefix thm:identification}}

We first show that, under either condition of Theorem~\ref{\mainprefix thm:identification}, the systems $B\lambda=b_T$ and $B^{\T}\theta=t$ admit solutions and that $\psi=\lambda^{\T} t$ for any solution to $B\lambda=b_T$.

Under condition (i) of Theorem~\ref{\mainprefix thm:identification}, let $w=(w_1,\ldots,w_J)^{\T}$ denote the mixture weights in Assumption~\ref{\mainprefix ass:mixture}. By Assumptions~\ref{\mainprefix ass:common-effect} and~\ref{\mainprefix ass:common-proxy},
\[
    m_T=\int q(u)\,dG_T(u)
    =\sum_{e=1}^J w_e m_e,
    \qquad
    \psi=\int\tau(u)\,dG_T(u)
    =\sum_{e=1}^J w_e t_e.
\]
Thus, $Bw=b_T$ and $\psi=w^{\T} t$.
Since $t\in\operatorname{col}(B^{\T})$, there exists $\theta$ such that $B^{\T}\theta=t$. For any $\lambda$ satisfying $B\lambda=b_T$, we have
\[
    \lambda^{\T} t-w^{\T} t
    =(\lambda-w)^{\T} B^{\T}\theta
    =\{B(\lambda-w)\}^{\T}\theta=0.
\]
Hence $\psi=\lambda^{\T} t$.

Under condition (ii) of Theorem~\ref{\mainprefix thm:identification}, let $\theta_0=(\alpha_0,\beta_0^{\T})^{\T}$ denote the coefficients in Assumption~\ref{\mainprefix ass:bridge}. Taking expectations with respect to $G_s$ and applying Assumptions~\ref{\mainprefix ass:common-effect} and~\ref{\mainprefix ass:common-proxy} gives
\[
    t_e=\alpha_0+\beta_0^{\T} m_e,\qquad
    \psi=\alpha_0+\beta_0^{\T} m_T.
\]
It follows that $B^{\T}\theta_0=t$ and $\psi=b_T^{\T}\theta_0$. Since $b_T\in\operatorname{col}(B)$, there exists $\lambda$ satisfying $B\lambda=b_T$. For any such $\lambda$,
\[
    \psi=b_T^{\T}\theta_0
    =\lambda^{\T} B^{\T}\theta_0
    =\lambda^{\T} t.
\]

Finally, under either condition, for any solutions $\lambda$ and $\theta$ to $B\lambda=b_T$ and $B^{\T}\theta=t$, respectively, we have
\[
    \psi=\lambda^{\T} t
    =\lambda^{\T} B^{\T}\theta
    =b_T^{\T}\theta.
\]
Since $b_T\in\operatorname{col}(B)$, the Moore--Penrose inverse satisfies $BB^\dagger b_T=b_T$. Thus, $\lambda=B^\dagger b_T$ is a particular solution, yielding
\[
    \psi=\lambda^{\T} t=b_T^{\T}\theta
    =t^{\T} B^\dagger b_T,
\]
which establishes~\eqref{\mainprefix eq:identification}.

\subsection{Proof of Theorem~\ref{\mainprefix th:linear}}

Let $M_c=(m_1-\bar m,\ldots,m_J-\bar m)$, where
$\bar m=J^{-1}\sum_{e=1}^Jm_e$. Under the conditions of
Theorem~\ref{\mainprefix thm:identification}, $b_T\in\operatorname{col}(B)$ and
$t\in\operatorname{col}(B^{\T})$. Consequently, the
population balancing weights and meta-regression coefficients
satisfy
\[
    \sum_{e=1}^J\lambda_e=1,\qquad
    \sum_{e=1}^J\lambda_e m_e=m_T,\qquad
    t_e=\alpha+\beta^{\T} m_e,\qquad
    \psi=\alpha+\beta^{\T} m_T.
\]

By Assumption~\ref{\mainprefix ass:sampling}, for each $e=1,\ldots,J$ and
$s\in\{1,\ldots,J,T\}$,
\[
    \widehat t_e-t_e=O_p(N^{-1/2}),\qquad
    \widehat m_s-m_s=O_p(N^{-1/2}).
\]
Since $\operatorname{rank}(B)=\min(K+1,J)$, we have
\[
    \operatorname{rank}(M_c)
    =\operatorname{rank}(B)-1
    =\min(K,J-1).
\]
Moreover, $\widehat M_c$ converges in probability to $M_c$
and, by construction,
$\operatorname{rank}(\widehat M_c)\leq\min(K,J-1)$.
It follows that
$\operatorname{rank}(\widehat M_c)=\operatorname{rank}(M_c)$
with probability tending to one. By continuity of the
Moore--Penrose inverse on matrices of fixed rank,
$\widehat M_c^\dagger\overset{p}{\longrightarrow}M_c^\dagger$.
The representations derived in Sections \ref{sec:balancing-weights} and \ref{sec:equivalence}
therefore imply
\[
    \widehat\lambda-\lambda=o_p(1),\qquad
    \widehat\beta-\beta=o_p(1).
\]

We next show that the contribution of the empirical imbalance
is asymptotically negligible. Define
\[
    \widehat r
    =\widehat m_T-\sum_{e=1}^J
    \widehat\lambda_e\widehat m_e.
\]
Since $\widehat\lambda$ minimizes the empirical imbalance
among all weights summing to one and $\lambda$ is feasible,
\begin{align*}
    \|\widehat r\|_2
    &\leq
    \left\|\widehat m_T-
    \sum_{e=1}^J\lambda_e\widehat m_e\right\|_2\\
    &=\left\|
    (\widehat m_T-m_T)
    -\sum_{e=1}^J\lambda_e(\widehat m_e-m_e)
    \right\|_2\\
    &=O_p(N^{-1/2}),
\end{align*}
where the first equality follows from population balance.

By the representation of $\widehat\lambda$ in \eqref{\mainprefix eq:estimator},
\[
    \widehat r
    =(I_K-\widehat M_c\widehat M_c^\dagger)
    (\widehat m_T-\widehat{\bar m}),
\]
where $I_K$ denotes the $K\times K$ identity matrix.
Since $\widehat M_c\widehat M_c^\dagger$ is the orthogonal
projection onto $\operatorname{col}(\widehat M_c)$,
$\widehat r$ is orthogonal to
$\operatorname{col}(\widehat M_c)$. Furthermore,
\[
    \widehat\beta=(\widehat M_c^\dagger)^{\T}\widehat t
    \in\operatorname{col}(\widehat M_c).
\]
Hence $\widehat\beta^{\T}\widehat r=0$, and consequently
\[
    \beta^{\T}\widehat r
    =(\beta-\widehat\beta)^{\T}\widehat r
    =o_p(N^{-1/2}).
\]

Using $t_e=\alpha+\beta^{\T} m_e$,
$\psi=\alpha+\beta^{\T} m_T$ and
$\sum_{e=1}^J\widehat\lambda_e=1$, we obtain
\begin{align*}
    \widehat\psi-\psi
    &=\sum_{e=1}^J\widehat\lambda_e
    (\widehat t_e-t_e)
    +\beta^{\T}\left(
    \sum_{e=1}^J\widehat\lambda_e m_e-m_T
    \right)\\
    &=\sum_{e=1}^J\widehat\lambda_e
    \left\{(\widehat t_e-t_e)
    -\beta^{\T}(\widehat m_e-m_e)\right\}
    +\beta^{\T}(\widehat m_T-m_T)
    -\beta^{\T}\widehat r\\
    &=\sum_{e=1}^J\lambda_e
    \left\{(\widehat t_e-t_e)
    -\beta^{\T}(\widehat m_e-m_e)\right\}
    +\beta^{\T}(\widehat m_T-m_T)
    +o_p(N^{-1/2}),
\end{align*}
where the last equality follows from
$\widehat\lambda-\lambda=o_p(1)$,
$\beta^{\T}\widehat r=o_p(N^{-1/2})$
and Assumption~\ref{\mainprefix ass:sampling}. This establishes \eqref{\mainprefix eq:linear} and the consistency
of $\widehat\psi$.

Finally, let $c_\beta=(1,-\beta^{\T})^{\T}$.
Multiplying \eqref{\mainprefix eq:linear} by $\sqrt{N}$ gives
\begin{align*}
    \sqrt{N}(\widehat\psi-\psi)
    &=
    \sum_{e=1}^J\lambda_e
    \sqrt{\frac{N}{n_e}}\,c_\beta^{\T}
    \sqrt{n_e}
    \begin{pmatrix}
        \widehat t_e-t_e\\
        \widehat m_e-m_e
    \end{pmatrix}\\
    &\quad+
    \sqrt{\frac{N}{n_T}}\,\beta^{\T}
    \sqrt{n_T}(\widehat m_T-m_T)
    +o_p(1).
\end{align*}
By Assumption~\ref{\mainprefix ass:sampling}, mutual independence of the population
samples and Slutsky's theorem,
\[
    \sqrt{N}(\widehat\psi-\psi)
    \overset{d}{\longrightarrow}\mathcal{N}(0,V),
\]
where
\[
    V=\sum_{e=1}^J\frac{\lambda_e^2}{\rho_e}
    c_\beta^{\T}\Sigma_e c_\beta
    +\frac{1}{\rho_T}\beta^{\T}\Sigma_T\beta.
\]
This establishes \eqref{\mainprefix eq:asymptotic-variance} and completes the proof.

\section{Derivation of the balancing weights in \texorpdfstring{\eqref{\mainprefix eq:estimator}}{(\ref*{\mainprefix eq:estimator})}}
\label{sec:balancing-weights}

Consider the constrained least-squares problem
\begin{equation}
    \min_{\lambda\in\mathbb{R}^J}
    \left\|\sum_{e=1}^J\lambda_e\widehat m_e
    -\widehat m_T\right\|_2^2
    \quad\text{subject to}\quad
    1_J^{\T}\lambda=1,
    \label{eq:balancing-optimization}
\end{equation}
where $1_J$ denotes the $J$-dimensional vector of ones. When multiple minimizers exist, we select the one with the smallest Euclidean norm.

Let
\[
    \widehat{\bar m}=\frac{1}{J}\sum_{e=1}^J\widehat m_e,
    \qquad
    \widehat M_c=
    (\widehat m_1-\widehat{\bar m},\ldots,
    \widehat m_J-\widehat{\bar m}).
\]
Any $\lambda$ satisfying $1_J^{\T}\lambda=1$ can be
written as
\[
    \lambda=\frac{1}{J}1_J+v,
    \qquad 1_J^{\T} v=0.
\]
Since $1_J^{\T}\lambda=1$ and $\widehat M_c1_J=0$,
we have
\[
    \sum_{e=1}^J\lambda_e\widehat m_e
    =\widehat{\bar m}+\widehat M_c\lambda
    =\widehat{\bar m}+\widehat M_c v.
\]
Moreover, since $1_J^{\T} v=0$, we have
\[
    \|\lambda\|_2^2
    =\left\|\frac{1}{J}1_J\right\|_2^2+\|v\|_2^2
    =\frac{1}{J}+\|v\|_2^2.
\]
Con\-se\-quent\-ly, finding the min\-i\-mum-norm solution to \eqref{eq:balancing-optimization} is equiv\-a\-lent to finding the min\-i\-mum-norm solution to
\[
    \min_{v\in\mathbb{R}^J}
    \left\|\widehat M_c v
    -(\widehat m_T-\widehat{\bar m})\right\|_2^2
    \quad\text{subject to}\quad
    1_J^{\T} v=0.
\]

By the properties of the Moore--Penrose inverse, the minimum-norm solution to the unconstrained least-squares problem is
\[
    \widehat v=\widehat M_c^\dagger
    (\widehat m_T-\widehat{\bar m}).
\]
Since
$\widehat v\in\operatorname{col}(\widehat M_c^{\T})
=\operatorname{null}(\widehat M_c)^\perp$
and $\widehat M_c1_J=0$, we have
$1_J^{\T}\widehat v=0$.
Thus, the unconstrained minimum-norm solution is feasible for the constrained problem, implying that the two problems attain the same minimum objective value. As every constrained minimizer is therefore also an unconstrained minimizer, $\widehat v$ is also the minimum-norm solution to the constrained least-squares problem. Since $\|\lambda\|_2^2=J^{-1}+\|v\|_2^2$, the unique minimum-norm solution to \eqref{eq:balancing-optimization} is therefore
\[
    \widehat\lambda
    =\frac{1}{J}1_J+\widehat M_c^\dagger
    (\widehat m_T-\widehat{\bar m}),
\]
which establishes~\eqref{\mainprefix eq:estimator}.

The same argument applies to the population counterparts of these quantities. In particular, when the balancing equations $B\lambda=b_T$ admit a solution, the minimum of the population objective function is zero. The resulting minimum-norm balancing weights therefore satisfy
\[
    \lambda=\frac{1}{J}1_J+M_c^\dagger(m_T-\bar m)
    =B^\dagger b_T,
\]
where $\bar m$ and $M_c$ are the population counterparts of $\widehat{\bar m}$ and $\widehat M_c$, respectively.

\section{Equivalence to linear meta-regression}
\label{sec:equivalence}

We show that the weighting estimator in \eqref{\mainprefix eq:estimator}
coincides with the prediction from the unweighted linear
meta-regression evaluated at $\widehat m_T$. Specifically, let
\begin{equation}\label{eq:meta-regression}
    (\widehat\alpha,\widehat\beta)
    \in\arg\min_{\alpha,\beta}
    \sum_{e=1}^J
    (\widehat t_e-\alpha-\beta^{\T}\widehat m_e)^2.
\end{equation}
When the solution is nonunique, we select the slope vector
with the smallest Euclidean norm.

Let $\widehat t=(\widehat t_1,\ldots,\widehat t_J)^{\T}$
and $\widehat{\bar t}=J^{-1}\sum_{e=1}^J\widehat t_e$.
For any fixed $\beta$, the minimizing intercept is
$\alpha=\widehat{\bar t}-\beta^{\T}\widehat{\bar m}$.
Substituting this expression into the objective function
yields the centered least-squares problem
\[
    \widehat\beta\in\arg\min_{\beta}
    \left\|\widehat t-\widehat{\bar t}1_J
    -\widehat M_c^{\T}\beta\right\|_2^2.
\]
By the properties of the Moore--Penrose inverse, the
minimum-norm solution is
\begin{align*}
    \widehat\beta
    &=(\widehat M_c^{\T})^\dagger
    (\widehat t-\widehat{\bar t}1_J)\\
    &=(\widehat M_c^\dagger)^{\T}\widehat t,
\end{align*}
where the second equality follows from
$(\widehat M_c^{\T})^\dagger
=(\widehat M_c^\dagger)^{\T}$ and
$1_J^{\T}\widehat M_c^\dagger=0$.

Consequently, the meta-regression prediction at the target
baseline means is
\begin{align*}
    \widehat\alpha+\widehat\beta^{\T}\widehat m_T
    &=\widehat{\bar t}
    +\widehat\beta^{\T}
    (\widehat m_T-\widehat{\bar m})\\
    &=\frac{1}{J}1_J^{\T}\widehat t
    +\widehat t^{\T}\widehat M_c^\dagger
    (\widehat m_T-\widehat{\bar m})\\
    &=\widehat t^{\T}
    \left\{\frac{1}{J}1_J+
    \widehat M_c^\dagger
    (\widehat m_T-\widehat{\bar m})\right\}\\
    &=\widehat t^{\T}\widehat\lambda
    =\widehat\psi,
\end{align*}
where the last line follows from the expression for the
balancing weights derived in Section~\ref{sec:balancing-weights}.
This equivalence holds for arbitrary $J$ and $K$, regardless
of whether exact balance of the estimated baseline means
is attainable.

\section{Simulation study}
\label{sec:simulation}

We conducted a simulation study to assess the finite-sample performance
of the proposed estimator. We varied whether the target distribution of
the unobserved effect modifiers was a mixture of their distributions in
the source trials (Assumption~3P) and whether the conditional average
treatment effect was an affine function of the conditional proxy means
(Assumption~3B). This yielded four scenarios in which both assumptions
held, only one held or neither held. We also investigated how estimation
precision changes as the baseline proxy means across the source trials
become closer to one another. Finally, we examined how ignoring
covariances among the estimated treatment effects and proxy means
affects confidence interval coverage.

\subsection{Simulation setting}
We considered a setting with three source trials and one target population, with \(500\) participants independently sampled from each. Within
each source trial, participants were independently randomized to treatment with probability $1/2$. Only baseline proxy measurements were available from the target population.

Let $U=(S,F)$, where $S=-1,0,1$ correspond to low, moderate and high disease severity, respectively, and $F\in\{0,1\}$
denotes a disease subtype. In trial $e$, severity level $e-2$ had probability $(1+2h)/3$ and each
other level had probability $(1-h)/3$ for $e=1,2,3.$ The parameter $h$ controls how much the distribution of disease
severity differs across the source trials.
Within each trial, subtype $F$ was independent of severity level $S$, with
prevalences of $0.2$, $0.8$ and $0.3$ in trials 1, 2 and 3,
respectively.

We generated
\begin{align*}
 W_1 &= 0.2+0.6\mathds{1}(S\geq 0)+\varepsilon_1,\qquad
 W_2 = 0.2+0.6\mathds{1}(S=1)+\varepsilon_2,\\
 Y(a)&=0.4+0.2S+a\{0.45S+d(F-0.5)\}+\eta_a,\qquad a\in\{0,1\}.
\end{align*}
For each $a$, $(\varepsilon_1,\varepsilon_2,\eta_a)$ was jointly normal,
independent of $(U,A)$, with zero means and standard deviations
$0.4$, $0.4$ and $0.25$. We set
$\operatorname{corr}(\varepsilon_1,\varepsilon_2)=r$ and
$\operatorname{corr}(\varepsilon_k,\eta_a)=c_a$ for $k=1,2$, with
$c_0=0.3$ and $c_1=0.1$. Thus, the conditional proxy means and treatment
effect were common to all populations, although
$\operatorname{cov}\{W_k,Y(a)\mid U\}=0.1c_a\ne 0$.

We considered four scenarios by varying the target distribution
$G_T$ and the strength of effect modification by disease
subtype, $d$, so that both, either one or neither of the
population mixture and effect bridge assumptions held, as summarized in Table~\ref{tab:simdesign}.

\begin{table}[!ht]
\centering
\caption{Simulation scenarios according to the population
mixture assumption (3P) and the effect bridge assumption (3B).}
\label{tab:simdesign}
\begin{tabular}{@{}lcc@{}}
\toprule
Target distribution of $U$ & Effect bridge holds ($d=0$)
& Effect bridge fails ($d=0.2$) \\
\midrule
Mixture of source distributions & 1 & 2 \\
Outside the mixture family & 3 & 4 \\
\bottomrule
\end{tabular}
\end{table}

In scenarios~1 and~2, we set
$G_T=0.2G_1+0.3G_2+0.5G_3$, so that
Assumption~\ref{\mainprefix ass:mixture} holds.
In scenarios~3 and~4, the target probabilities of
$S=-1,0,1$ were $0.9$, $0.05$ and $0.05$, respectively,
and $F$ was independent of $S$ with prevalence $0.5$.
Since the proportion of individuals with $S=-1$ in the
target population exceeded that in every source trial,
Assumption~\ref{\mainprefix ass:mixture} fails.

In scenarios~1 and~3, we set $d=0$, so that
\[
    \tau(U)=0.45S=-0.75+0.75\{q_1(U)+q_2(U)\},
\]
where $q_k(U)=\E(W_k\mid U)$. Thus,
Assumption~\ref{\mainprefix ass:bridge} holds.
In scenarios~2 and~4, we set $d=0.2$. The conditional
treatment effect then varies with disease subtype at a
given level of severity, whereas neither conditional proxy
mean does. Consequently, Assumption~\ref{\mainprefix ass:bridge} fails.

The resulting target average treatment effect was
$\psi=0.135h-0.07d$ in scenarios~1 and~2 and
$\psi=-0.3825$ in scenarios~3 and~4. 

Within each scenario, we further varied $h$, which controls
the separation between the source proxy means, and $r$,
the correlation between the two proxy measurement errors. First, we considered $h\in\{0.3,0.7\}$, with smaller values
of $h$ corresponding to less separation between the source
proxy means. Under the data-generating mechanism, the matrix
of source baseline summaries is
\[
    B=
    \begin{pmatrix}
        1 & 1 & 1\\
        0.6-0.4h & 0.6+0.2h & 0.6+0.2h\\
        0.4-0.2h & 0.4-0.2h & 0.4+0.4h
    \end{pmatrix},
\]
with $\det(B)=0.36h^2$. Thus, $B$ is nonsingular for both
values of $h$ considered but approaches singularity as $h$
decreases towards zero. Smaller values of $h$ therefore provide a more challenging
setting for assessing the finite-sample accuracy of the
asymptotic approximation in Theorem~\ref{\mainprefix th:linear}.

In scenarios~1 and~2, the population
balancing weights remain $(0.2,0.3,0.5)^{\T}$ for both
values of $h$ because the target population is a fixed
mixture of the source populations. In scenarios~3 and~4,
the target distribution remains fixed, and decreasing $h$
from $0.7$ to $0.3$ changes the balancing weights from
$(1.14,-0.07,-0.07)^{\T}$ to $(2.22,-0.61,-0.61)^{\T}$,
requiring greater extrapolation. Second, we considered $r\in\{-0.5,0.5\}$ to examine how
the correlation between the proxy measurement errors
affects inference when covariances among the estimated
summaries are ignored.

The data-generating mechanism also illustrates the
phenomenon described in Example~\ref{\mainprefix example} of the main paper,
where the target average treatment effect is identifiable
despite the failure of conditional transportability given
the observed proxies. To see this, consider scenario~2
with $h=0.7$ and $r=0.5$. At $w_0=(0.5,0.5)^{\T}$,
standard properties of the multivariate normal distribution
give
\begin{align*}
    \E_e\{Y(1)-Y(0)\mid W=w_0\}
    =
    \left(0.45+\frac{0.075}{1+r}\right)
    \E_e(S\mid W=w_0)
    +d\{{\pr}_e(F=1)-0.5\}.
\end{align*}
Evaluating the conditional expectations by Bayes' rule
yields conditional average treatment effects of
$-0.4295$, $0.0600$ and $0.3295$ in trials~1, 2 and~3,
respectively. Thus, even at the same observed proxy values,
the conditional average treatment effects differ substantially
across trials. Nevertheless, the target average treatment
effect remains identifiable by Theorem~\ref{\mainprefix thm:identification} because the
population mixture assumption holds and $B$ is nonsingular.

Combining the four scenarios with the two values of \(h\) and the two values of \(r\) yielded \(16\) simulation settings. We conducted \(5000\) Monte Carlo replications for each setting. In each replication, we estimated trial-specific treatment effects by differences in sample means between treatment arms and baseline summaries by their corresponding sample averages. We then applied the plug-in estimator in \eqref{\mainprefix eq:estimator} to estimate the target population treatment effect. 

For inference, we constructed nominal $95\%$ Wald confidence
intervals as described in Section~\ref{\mainprefix sec:estimation}.
We compared two approaches to variance estimation according
to the information available from the source trials and
the target population. The first assumed that estimates of
the full covariance matrices $\Sigma_e$ and $\Sigma_T$ were
available (joint method). We obtained these estimates from
the simulated individual participant data. The second assumed
that only marginal standard errors of the estimated treatment
effects and baseline proxy means were available, as is common
in practice (diagonal method). In this case, we approximated
the covariance matrices by setting all off-diagonal elements
to zero. Both methods yielded identical point estimates but
differed in their estimates of the asymptotic variance.

We assessed point estimation using empirical bias and root
mean squared error (RMSE), and interval estimation using
empirical coverage and median interval length.

\subsection{Simulation results}

Table~\ref{tab:simulation} summarizes the results for all $16$
settings. When the source proxy means were well separated
($h=0.7$), the absolute empirical bias was below $0.002$ in
scenarios~1--3 for both values of $r$. Scenarios~2 and~3 illustrate
the two routes to identification in Theorem~\ref{\mainprefix thm:identification}. In scenario~2,
the population mixture assumption ensured identification even
though neither proxy measured disease subtype, an unobserved
effect modifier. In scenario~3, the effect bridge ensured
identification even though the target distribution of $U$ could
not be expressed as a mixture of the source distributions.

As $h$ decreased from $0.7$ to $0.3$, the loss of precision was
particularly pronounced in scenario~3. Although the effect bridge
held in both scenarios~1 and~3, the population balancing weights
remained unchanged in scenario~1, whereas greater extrapolation
was required in scenario~3. For $r=0.5$, the RMSE increased from
$0.039$ to $0.043$ in scenario~1 and from $0.054$ to $0.121$ in
scenario~3. In scenario~3, the median length of the joint interval
more than doubled, from $0.213$ to $0.451$. At $h=0.3$, scenario~3
also had the largest absolute empirical bias among scenarios~1--3,
with values of $0.0084$ for $r=0.5$ and $0.0045$ for $r=-0.5$.

In scenario~4, neither identification condition held, and the
proposed estimator exhibited substantial bias. The population
balancing weights reproduced the target distribution of disease
severity but failed to recover the target prevalence of disease
subtype. Since subtype also modified the treatment effect, this
discrepancy led to bias. Let $\psi_*$ denote the probability
limit of the proposed estimator. By Proposition~\ref{\mainprefix prop:bias},
\[
    \psi_*-\psi
    =d\left\{
        \sum_{e=1}^3\lambda_e{\pr}_e(F=1)-{\pr}_T(F=1)
    \right\}
    =-0.2\left(\frac{1}{15}+\frac{119}{600h}\right).
\]
As $h$ decreased from $0.7$ to $0.3$, the asymptotic bias more
than doubled in magnitude, from $-0.070$ to $-0.146$. The
corresponding empirical biases were approximately $-0.073$ and
$-0.157$ for both values of $r$. 

To assess the effect of omitting covariances on coverage, we
focused on scenarios~1--3, where the conditions of Theorem~\ref{\mainprefix th:linear} held.
For $h=0.7$, coverage of the joint intervals ranged from
$94.6\%$ to $95.2\%$. Coverage of the diagonal intervals ranged
from $92.0\%$ to $94.1\%$ for $r=0.5$ and from $96.7\%$ to
$97.3\%$ for $r=-0.5$. In scenario~1, for example, increasing
$r$ from $-0.5$ to $0.5$ increased the median length of the
joint interval from $0.122$ to $0.150$, whereas the median
length of the diagonal interval was $0.135$ in both cases.
When $h=0.3$, the joint method was slightly conservative,
with empirical coverage ranging from $96.1\%$ to $96.8\%$
across scenarios~1--3, whereas coverage of the diagonal
method ranged from $95.2\%$ to $98.1\%$. The slight overcoverage of the joint method may reflect
the reduced accuracy of the first-order approximation
when $B$ is close to singular.

These findings illustrate that ignoring
covariances among the estimated summaries can lead to either
undercoverage or overcoverage. We therefore recommend that
trial investigators report the joint covariance matrix of
the estimated treatment effects and baseline proxy means
to facilitate more accurate inference in subsequent
evidence synthesis.

\begin{table}[!htbp]
\centering
\caption{Empirical bias and root mean squared error (RMSE) of the
proposed estimator, and empirical coverage (\%) and median length
of nominal 95\% confidence intervals based on the joint and
diagonal covariance estimators, over $5000$ replications.}
\label{tab:simulation}
\small
\setlength{\tabcolsep}{5pt}
\begin{tabular}{@{}ccrrrrrr@{}}
\toprule
& & & & \multicolumn{2}{c}{Coverage (\%)}
      & \multicolumn{2}{c}{Median length} \\
\cmidrule(lr){5-6}\cmidrule(lr){7-8}
Scenario & $h$ & Bias & RMSE
& Joint & Diagonal & Joint & Diagonal \\
\midrule
\multicolumn{8}{l}{\textit{Panel A.} $r=0.5$} \\
\addlinespace[3pt]
1 & 0.7 & $ 0.0013$ & 0.039 & 94.88 & 92.02 & 0.150 & 0.135 \\
  & 0.3 & $ 0.0007$ & 0.043 & 96.16 & 95.20 & 0.166 & 0.158 \\
\addlinespace[3pt]
2 & 0.7 & $-0.0010$ & 0.041 & 94.58 & 92.24 & 0.155 & 0.141 \\
  & 0.3 & $-0.0006$ & 0.047 & 96.28 & 96.46 & 0.184 & 0.185 \\
\addlinespace[3pt]
3 & 0.7 & $-0.0012$ & 0.054 & 95.24 & 94.10 & 0.213 & 0.204 \\
  & 0.3 & $-0.0084$ & 0.121 & 96.10 & 96.70 & 0.451 & 0.466 \\
\addlinespace[3pt]
4 & 0.7 & $-0.0731$ & 0.092 & 78.24 & 76.08 & 0.221 & 0.214 \\
  & 0.3 & $-0.1572$ & 0.204 & 86.94 & 90.56 & 0.485 & 0.517 \\
\midrule
\multicolumn{8}{l}{\textit{Panel B.} $r=-0.5$} \\
\addlinespace[3pt]
1 & 0.7 & $ 0.0012$ & 0.031 & 95.22 & 96.88 & 0.122 & 0.135 \\
  & 0.3 & $ 0.0003$ & 0.036 & 96.50 & 98.04 & 0.145 & 0.159 \\
\addlinespace[3pt]
2 & 0.7 & $-0.0008$ & 0.034 & 94.72 & 96.68 & 0.130 & 0.142 \\
  & 0.3 & $-0.0015$ & 0.045 & 96.80 & 98.02 & 0.176 & 0.187 \\
\addlinespace[3pt]
3 & 0.7 & $-0.0008$ & 0.046 & 95.14 & 97.34 & 0.181 & 0.204 \\
  & 0.3 & $-0.0045$ & 0.110 & 96.82 & 98.08 & 0.417 & 0.467 \\
\addlinespace[3pt]
4 & 0.7 & $-0.0725$ & 0.087 & 71.52 & 79.00 & 0.192 & 0.214 \\
  & 0.3 & $-0.1571$ & 0.202 & 85.48 & 91.68 & 0.469 & 0.519 \\
\bottomrule
\end{tabular}

\medskip
\begin{minipage}{0.95\linewidth}
\footnotesize
\textit{Note.}
Both identifying assumptions hold in scenario~1, only the
population mixture assumption holds in scenario~2, only the
effect bridge assumption holds in scenario~3, and neither
holds in scenario~4. The parameter $h$ controls the separation
between source proxy means, and $r$ denotes the correlation
between the two proxy measurement errors.
\end{minipage}
\end{table}

\end{document}

\end{document}